# Magneto-optical diffraction as a reciprocal-space probe of skyrmion-lattice ordering

Jakub Zázvorka[1*], Martin Veis[1]

[1] Charles University, Faculty of Mathematics and Physics, Institute of Physics, Ke Karlovu 5, 121 16, Praha.

* corresponding author: jakub.zazvorka@matfyz.cuni.cz

## Abstract

Magnetic skyrmion lattices are a tuneable two-dimensional model system whose collective order governs their use in unconventional computing and their two-dimensional phase behaviour. Quantifying this order usually requires real-space imaging with individual skyrmion segmentation or large-scale scattering facilities. Here we introduce magneto-optical diffraction of visible light as a fast, contactless, and lensless reciprocal space probe of skyrmion lattice ordering. The method reads the lattice periodicity from the radius of the diffraction ring and the angular order from its harmonic content, from a single diffraction frame and without imaging optics or skyrmion-by-skyrmion analysis. It distinguishes an ordered skyrmion lattice from a periodic but non-topological domain state, separates the sixfold and twelvefold symmetries that mark a multigrain, poly-hexatic lattice. Its metrics can be calibrated against the real-space bond-orientational order parameter across the full order range using lithographic reference lattices. A validation against Kerr microscopy on a CoFeB multilayer confirms that the diffraction reproduces the field and temperature dependence of the ordering. The approach turns the order of a skyrmion ensemble into a direct, rapid reciprocal-space readout, opening magneto-optical diffraction for in-situ studies of two-dimensional ordering and phase transitions and for monitoring and screening skyrmion-hosting systems.

# Introduction:

Magnetic skyrmions are localized, topologically protected spin textures that behave as stable, particle-like objects in magnetic thin films [1, 2]. They can be nucleated, moved at low current densities, and detected, which has made them candidates for memory and logic and, more recently, for unconventional computing [2, 3]. Beyond single-skyrmion devices, ensembles of many interacting skyrmions have been proposed for probabilistic and reservoir computing, where the collective state of the ensemble carries the function [4-6]. The observation of room-temperature skyrmions in sputtered heavy-metal and ferromagnet multilayers, including CoFeB-based stacks, brought these textures into materials compatible with device fabrication [7].

With the average spatial density raised, skyrmions interact and arrange into two-dimensional lattices, seen in real space as skyrmion crystals [8] and realized in ultrathin films as tuneable two-dimensional systems [9, 10]. It was reported that such a lattice is a two-dimensional particle system whose size and spacing are set by temperature and field, and its melting from an ordered solid to a liquid can proceed through an intermediate hexatic phase, following the Kosterlitz, Thouless, Halperin, Nelson and Young theory [11-13]. What separates these phases is the degree of translational and angular order. Real observable lattices are rarely single crystals; they break into differently oriented grains and into polyhexatic or polycrystalline states, with defects and grain boundaries setting the orientational order [14-18]. Measuring this ordering and tracking how it changes with field and temperature is vital for further use of skyrmion ensembles and for studying two-dimensional phase behaviour.

Magneto-optical effects serve as a direct and contactless probe of the magnetic state and its domain structure [19]. Polarization-dependent Kerr microscopy resolves individual domains and skyrmions in real space and has been used to image skyrmion lattices, their dynamics, and their phase behaviour [9, 20]. Real-space imaging, however, needs imaging optics, uniform illumination, and a per-object evaluation in which every skyrmion is detected, and its local neighbourhood is analysed to obtain an order parameter. Related real-space methods, such as Lorentz transmission electron microscopy and electron holography, carry a comparable overhead [16, 21]. These approaches are powerful and remain the reference, yet for the ordering of a periodic lattice, the quantities of interest, the periodicity, and its angular order, are encoded more directly in reciprocal space.

Magneto-optical diffraction from magnetic gratings and domain patterns has been studied for decades [22-25], including diffraction by lattices of magnetic vortices and other periodic magnetic nanostructures [26-28]. Recently, it was used as a probe of domain-wall motion at ultrafast timescales [29]. In the diffraction method, periodic magnetic textures diffract light, and the resulting diffraction pattern is the reciprocal-space image of those textures. The radius of the ring gives the periodicity, and the angular distribution of the intensity gives the orientational order. The pattern can be collected without imaging optics, in a lensless geometry [30]. For skyrmion lattices, the reciprocal space measurement is in fact an established one: the lattice order of nanometre-sized skyrmions has been characterized by resonant x-ray scattering, where the sixfold Bragg pattern and its splitting into domains report the lattice order and its grain structure directly [31]. An optical, tabletop diffraction measurement of micrometer-sized skyrmions using visible light brings this reciprocal-space reading into magneto-optics, and, through the angular structure of the diffraction pattern, it distinguishes a periodic but non-topological domain state from an ordered skyrmion lattice.

In this work, we establish magneto-optical diffraction as a direct probe of the angular ordering of a skyrmion lattice. We quantify the order from the harmonic content of the diffraction ring, calibrate it against the real-space bond-orientational order parameter using lithographic reference lattices spanning 0.54 to 0.97, and validate it on a CoFeB-based multilayer using Kerr microscopy across field and temperature. The measurement extracts the collective order of a skyrmion ensemble from a single diffraction frame, without imaging optics or segmenting individual skyrmions, and distinguishes the sixfold and twelvefold symmetries that characterize an ordered lattice from those of a multigrain or non-topological domain state. The lattice studied here is only moderately ordered, a liquid with an emerging hexatic character, so it is a demanding low-order test, while the reference lattices show that the same metrics track the order up to the well-ordered, near-hexatic regime.

## Experimental:

### *Diffraction setup:*

The magneto-optical diffraction setup works in a near-normal-incidence reflection geometry, with the illumination and detection paths separated by about 10 degrees. The incidence can be lowered toward normal without a notable effect on the result, similar to a microscope geometry. A laser module illuminates the sample through a 1 mm-diameter pinhole aperture, which defines the probed spot and ensures that the signal averages over a large number of magnetic domains. The beam is linearly polarized before the sample, and the reflected diffracted light passes through an analyzer set close to the crossed position, about 5 mdeg from the crossing point. A beam stop blocks the intensity of the zeroth-order reflection to prevent oversaturation. The diffracted light is recorded by a Thorlabs Zelux monochrome CMOS camera at 30 dB gain and a typical exposure time of 100 ms or 200 ms. The used polarizer and analyzer are Thorlabs LPVISC050, with high attenuation in the used light wavelength range.

A central feature of the method is that it needs no imaging optics. Unlike Kerr microscopy, which forms a real-space image and requires an objective and matched illumination, the diffraction pattern already sits in reciprocal space and can be collected by a bare sensor.

A collection lens is optional and only matches the angular spread of the diffraction ring to the detector size. The setup therefore reduces to a source, a polarizer and analyzer pair, and a camera, being a representative of lensless optics measurement.

The out-of-plane field is generated by a custom coreless air coil driven by a Keithley 2461 stabilized current source. The coreless design avoids remanence, which is needed for reliable operation in the microtesla range, and the coil is calibrated to offset the Earth's magnetic field. Sample temperature is set by a thermoelectric element (TEC 127100) supplied by a B&K Precision source, with a thermocouple mounted next to the sample for temperature readout. The accessible range in the present configuration is from room temperature to about 45 °C, limited by the diffraction-collection quality, TEC parameters, and the controller current limit.

*Sample Setup:*

The studied sample is a Ta(5)/$Co_{20}Fe_{60}B_{20}$(1.0)/Ta(0.08)/MgO(2)/Ta(5) multilayer (thicknesses in nm), grown by magnetron sputtering on a Si(100) substrate with native oxide, similar to the material used previously for skyrmion and skyrmion-lattice studies [7, 9]. The material stack exhibits perpendicular magnetic anisotropy and hosts a multi-domain state at room temperature. Labyrinth domains and skyrmions are accessible through an in-plane field or through thermal cycling. The sample was characterized by magneto-optical hysteresis loops over the investigated temperature range (Fig. S1), which confirms perpendicular anisotropy and vanishing remanence. On heating, the effective anisotropy decreases, and the sample approaches a spin-reorientation transition (SRT), at which the magnetization turns in-plane.

Because the present setup has no in-plane field for lattice generation as in [9], the skyrmion lattice is prepared by thermal cycling. The sample is heated toward the SRT, an out-of-plane field is applied, and the sample is subsequently cooled down. Topological charge condenses on cooling [32-34], and a skyrmion lattice forms with parameters defined by the temperature and external field. An ordered lattice established this way can persist across several temperatures, so the state is scanned through temperature at constant field rather than regenerated at each point.

*Kerr Microscopy:*

Real-space images were taken with a modified Olympus polarization microscope using two crossed polarizers for magneto-optical contrast. The microscope was fitted with an out-of-plane coil and a TEC element to match the field and temperature conditions of the diffraction setup, enabling a direct comparison of the two probes on the same domain states.

## Results and discussion:

At room temperature, the sample shows a static multi-domain state. On heating, a labyrinth pattern develops, and at the highest accessible temperatures, the contrast weakens as the sample approaches the spin-reorientation transition (SRT) and the magnetization turns in-plane. Preparing the skyrmion lattice via the thermal-cycling procedure described in the Experimental section yields the lattice state, confirming that the sample hosts skyrmion lattices and that these can be prepared with different degrees of order. A representative lattice is shown in Fig. 1a. The real-space evaluation places the lattice in a liquid state with an emerging transition toward hexatic order, in line with [9, 11], albeit with a temperature offset and showing a lower angular orientation value. The lattice is therefore not a single, oriented crystal but a collection of differently oriented grains [14, 15], a situation the diffraction analysis has to account for.

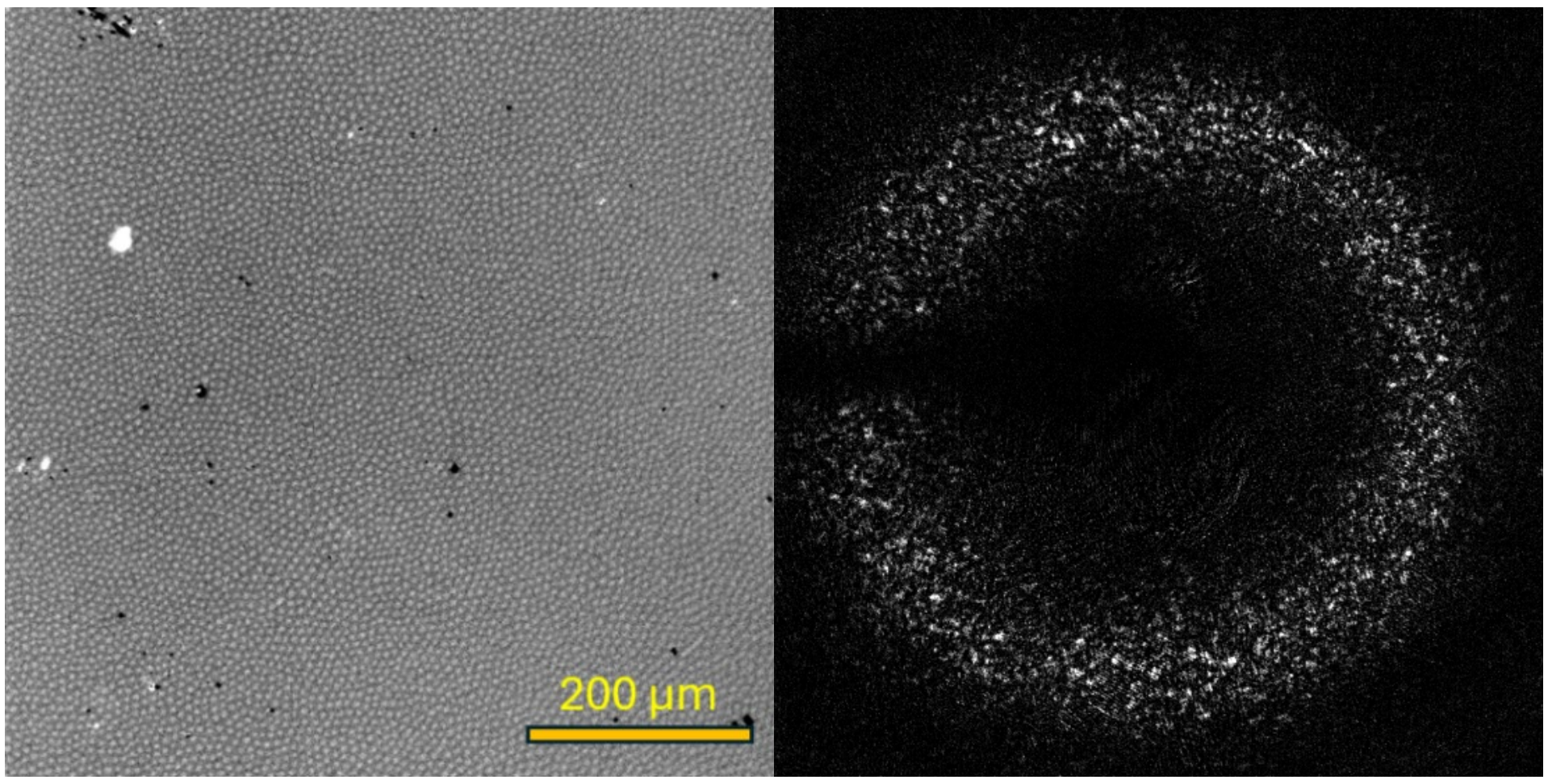

**Figure 1.** Real-space and reciprocal-space views of the same skyrmion-lattice state. (a) Kerr microscopy image of a skyrmion lattice prepared by thermal cycling, recorded at an out-of-plane field of 30 µT and a temperature of 40 °C. (b) Magneto-optical diffraction pattern of the same state under matched conditions. The radius of the diffraction ring encodes the lattice mean distance, and the azimuthal intensity distribution encodes the angular order. The dark wedge on the right is the shadow of the beam-stop arm.

The diffraction measurement produces a ring pattern whose intensity and radius vary with the magnetic state [23, 24]. That the ring originates from the magnetic domains is confirmed by applying a field large enough to saturate the sample. At saturation, the pattern vanishes and reappears when the field is returned to zero. The ring radius is set by the periodicity of the domain structure, and a comparison with the Kerr images yields a calibration of 200 px to about 12 micrometers for the average interdomain periodicity.

Because the analysis works in reciprocal space, we keep the ring radius in camera pixels throughout. Figure 1b shows the diffraction pattern of the state imaged in Fig. 1a.

The pattern changes with the external field and temperature, and we evaluate it to reveal the skyrmion lattice and its ordering. The evaluation is described in the Supplementary Information. In short, we locate the ring, accumulate the intensity along it into an azimuthal profile, and analyse that profile for its sixfold and higher harmonic content, together with its circular autocorrelation. Because the lattice is a liquid of several differently oriented grains rather than a single orientation, the sixfold order is distributed over the family of harmonics at multiples of six, so we consider these higher members and not only the plain sixfold term.

From the azimuthal profile, we extract the normalized harmonic coefficients $C_n$, where each $C_n$ is the amplitude of the n-fold angular modulation of the ring intensity, normalized to be independent of exposure and gain. The sixfold coefficient $C_6$ measures the plain sixfold modulation expected from a single oriented triangular lattice, and the twelvefold coefficient $C_{12}$ captures the sharpening of the reflections and the presence of grains rotated by 30 degrees. To combine the whole family into a single number, we use the sixfold power fraction $F_6$, defined as the share of the total angular power of the ring that falls in the harmonics at multiples of six. Parameter $F_6$ reports the hexagonal order even when the lattice is split into several orientations, which makes it the most suitable single metric for our multigrain state. A fuller description of the metrics is given in the Supplementary Information.

Figure 2a shows the angular orientation parameter $\langle|\psi_6|\rangle$ value as a function of the external magnetic field and the temperature, evaluated from Kerr microscopy of the skyrmion lattice state. The map shows distinct regions of higher ordering values, almost symmetrical in the field at similar temperatures. The order dependency is comparable to that reported in [9], albeit with lower amplitudes. Direct imaging shows that skyrmion lattices form during heating and cooling cycles under various field conditions and thus can be investigated by diffraction. Notably, around zero field values, there is a stripe or labyrinth domain phase where an average periodicity is visible, but no order is expected as a negligible amount of skyrmions is nucleated, which do not produce an angularly ordered system [35].

Figure 2b shows the two-dimensional map of harmonic power fraction $F_6$ as a function of field and temperature. Higher values occur around fields of ±25 to ±30 microtesla and temperatures of 40 to 45°C. Each state is prepared by heating to the SRT, setting the out-of-plane field, and cooling, so an ordered lattice, once established, can persist across several temperatures. The state is therefore scanned through temperature at a constant field rather than regenerated at each field and temperature point. This differs from [9], where a new lattice is generated for every field-temperature combination, meaning the maps reflect the evolution of a single prepared lattice rather than independent preparations.

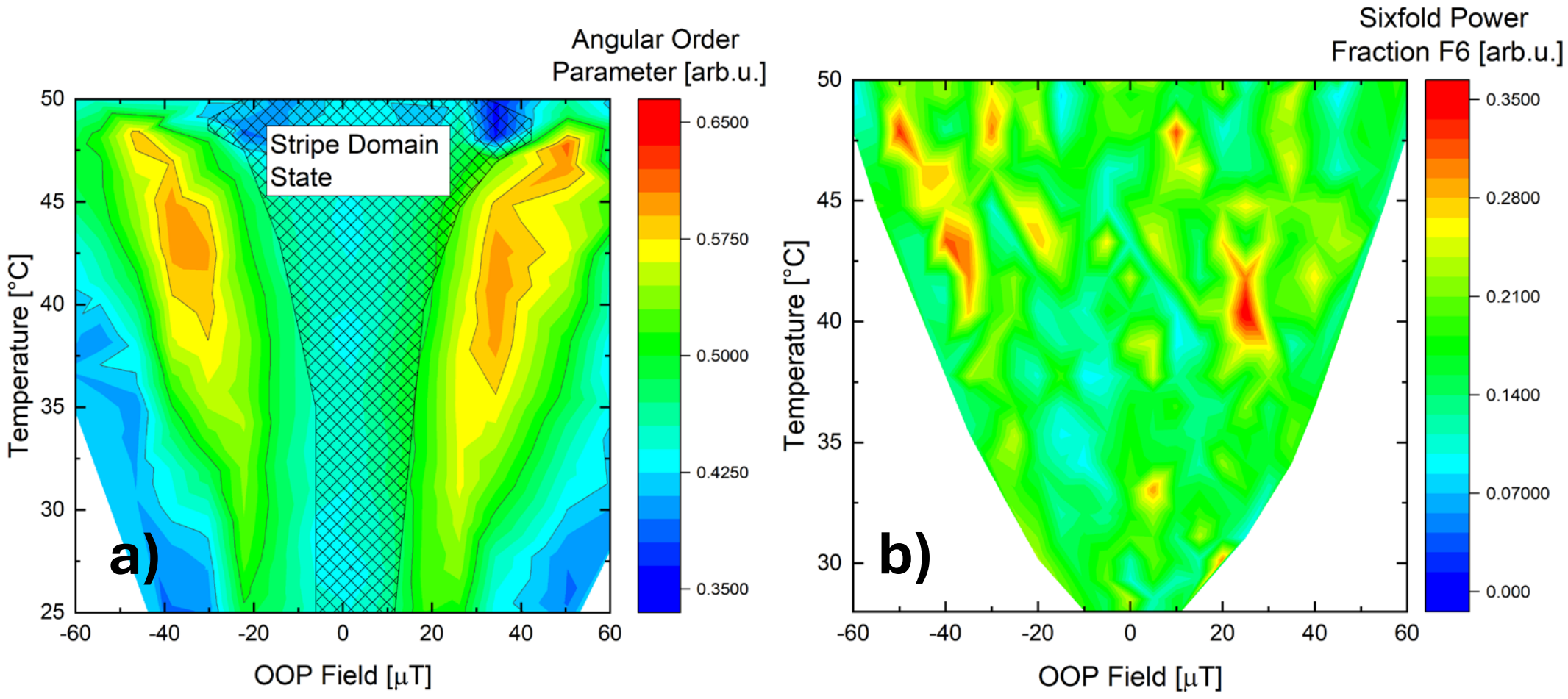

**Figure 2.** Angular ordering of the skyrmion lattice as a function of out-of-plane field and temperature. a) Real-space bond-orientational order parameter $\langle|\psi_6|\rangle$ evaluated from Kerr microscopy. (b) Sixfold power fraction $F_6$ from the magneto-optical diffraction pattern.

A direct test of the method is whether it separates an ordered skyrmion lattice from a periodic but non-topological domain state. We compare two states at the same temperature, one from the high-F6 region and one near zero field, shown in Figure 3. The ordered lattice, at -30 µT and 43 °C, shows an accentuated C6 component and an autocorrelation with clear maxima at the angles of sixfold symmetry. The near-zero-field state, a labyrinth of comparable periodicity, shows only a twofold modulation from illumination, with no significant sixfold or twelvefold amplitude, and its autocorrelation is angularly featureless. The diffraction therefore distinguishes the two states by their angular order alone, even though both produce a diffraction ring of similar radius, which a periodicity-only measurement could not separate.

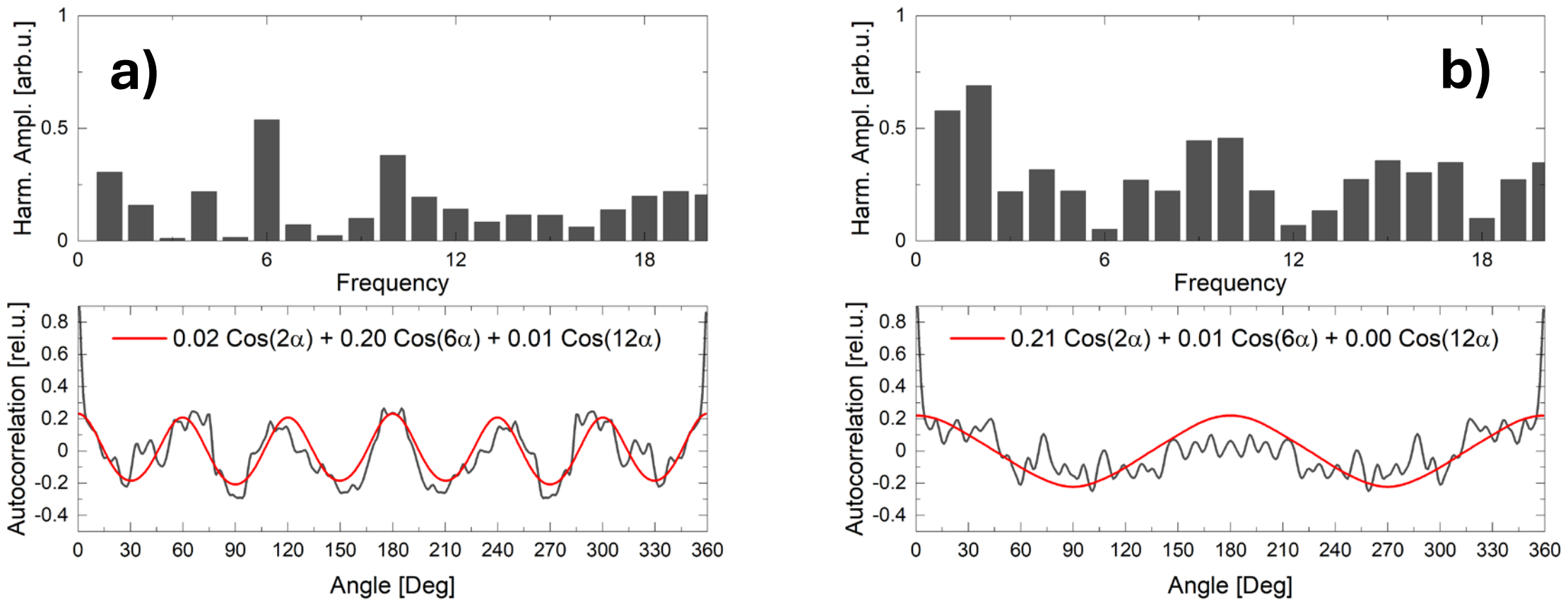

**Figure 3.** Harmonic coefficients and circular autocorrelation of the diffraction ring at two states at the same temperature. (a) Ordered lattice at -30 µT and 43 °C (high sixfold order). (b) Near-zero-field labyrinth state of comparable periodicity (low sixfold order).

An advantage of the harmonic analysis is that it separates the different angular symmetries. Figure 4 compares the sixfold amplitude $C_6$ (left) with the summed amplitude $C_6+C_{12}$ (right) as a function of field and temperature. The $C_6$ map shows a single strong maximum at one field polarity. When $C_{12}$ is included, maxima appear at both polarities. At the opposite polarity, a more pronounced twelvefold component must be present. A dominant twelvefold contribution is a signature of a lattice with several grains rotated relative to each other, since two grains rotated by 30 degrees cancel in the sixfold term but add in the twelvefold one [14, 31]. The polarity that favours the twelvefold component, therefore, corresponds to a more disordered, multigrain lattice. We attribute the preference for one polarity to the magnetic history of the measurement. Before each field and temperature sweep, the sample is saturated at positive field polarity, so every sweep starts from the same saturated state. Because the hysteresis loop is not perfectly symmetric in the field, the subsequent lattice preparation is biased toward one field direction. Separating these contributions and reading the asymmetry directly from the map is specific to reciprocal-space measurements.

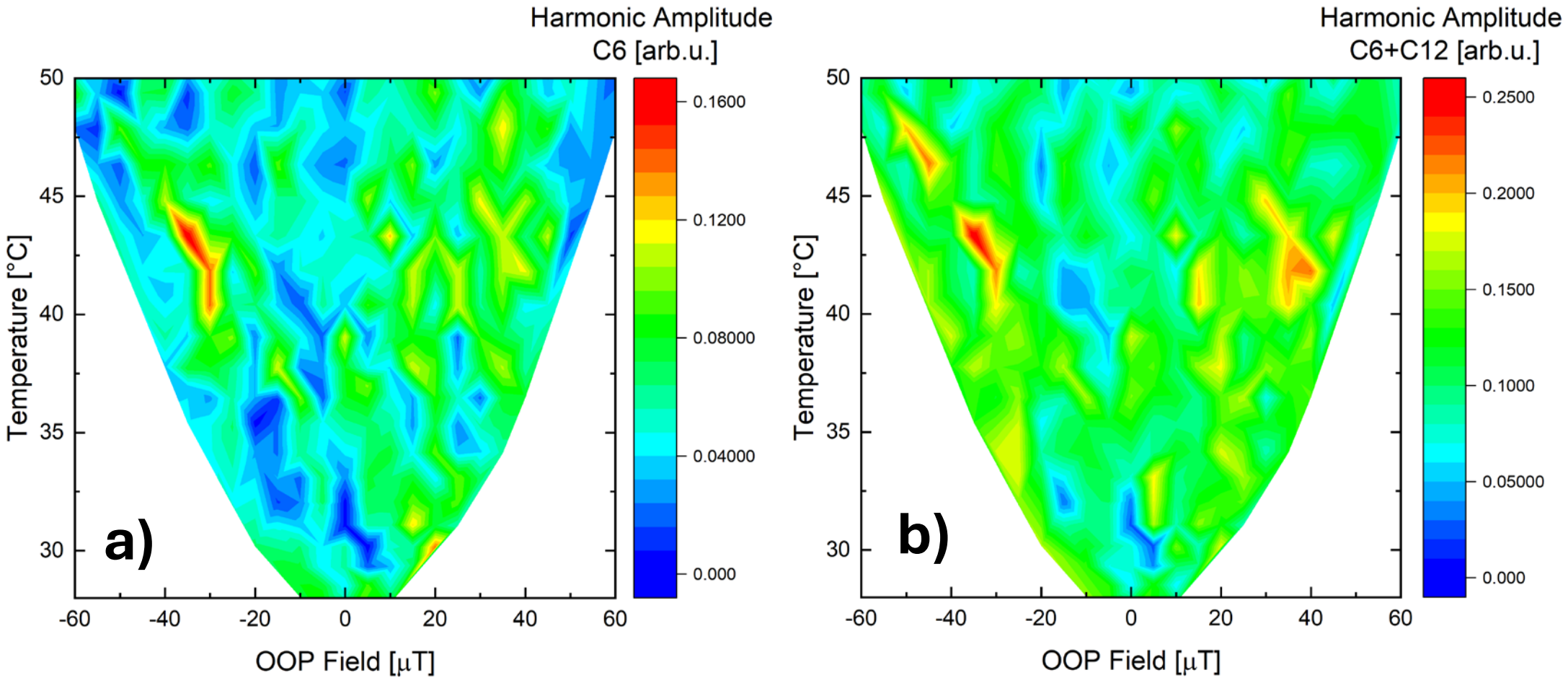

**Figure 4.** Field and temperature maps of the harmonic amplitudes. (a) Sixfold amplitude $C_6$, with a single maximum at one field polarity. (b) Summed amplitude $C_6+C_{12}$, in which maxima appear at both polarities. The additional weight at the opposite polarity reflects a more pronounced twelvefold, multigrain contribution. The polarity asymmetry follows the magnetic history of the preparation (see text).

To establish that the harmonic metrics measure angular order quantitatively and across the full range, including well-ordered lattices, we calibrate them against reference lattices of known order. We prepared artificial textures that resemble a skyrmion lattice, produced by lithography from masks generated by micromagnetic simulations, with the skyrmion size scaled to a radius of about 2 micrometers (details in the Supplementary Information). By varying the simulation field, the reference lattices span angular orientational order parameters from 0.54 to 0.97, from a poorly ordered to a nearly perfect hexagonal lattice. Measured and evaluated using the same pipeline, they provide calibration equations relating the harmonic metrics to $\langle|\psi_6|\rangle$. The sum of harmonics $C_6+C_{12}$ gives the strongest, monotonic correlation with $\langle|\psi_6|\rangle$ across the full range,

$$\langle|\psi_6|\rangle_{C6} = 0.9978 + 0.1763 \ln(C_6 + C_{12})$$

$$\langle|\psi_6|\rangle_{F6} = 0.1289 + 0.91\sqrt{F_6}$$

which shows that the diffraction metrics resolve the angular order not only in our moderately ordered sample but also in well-ordered lattices of primary interest.

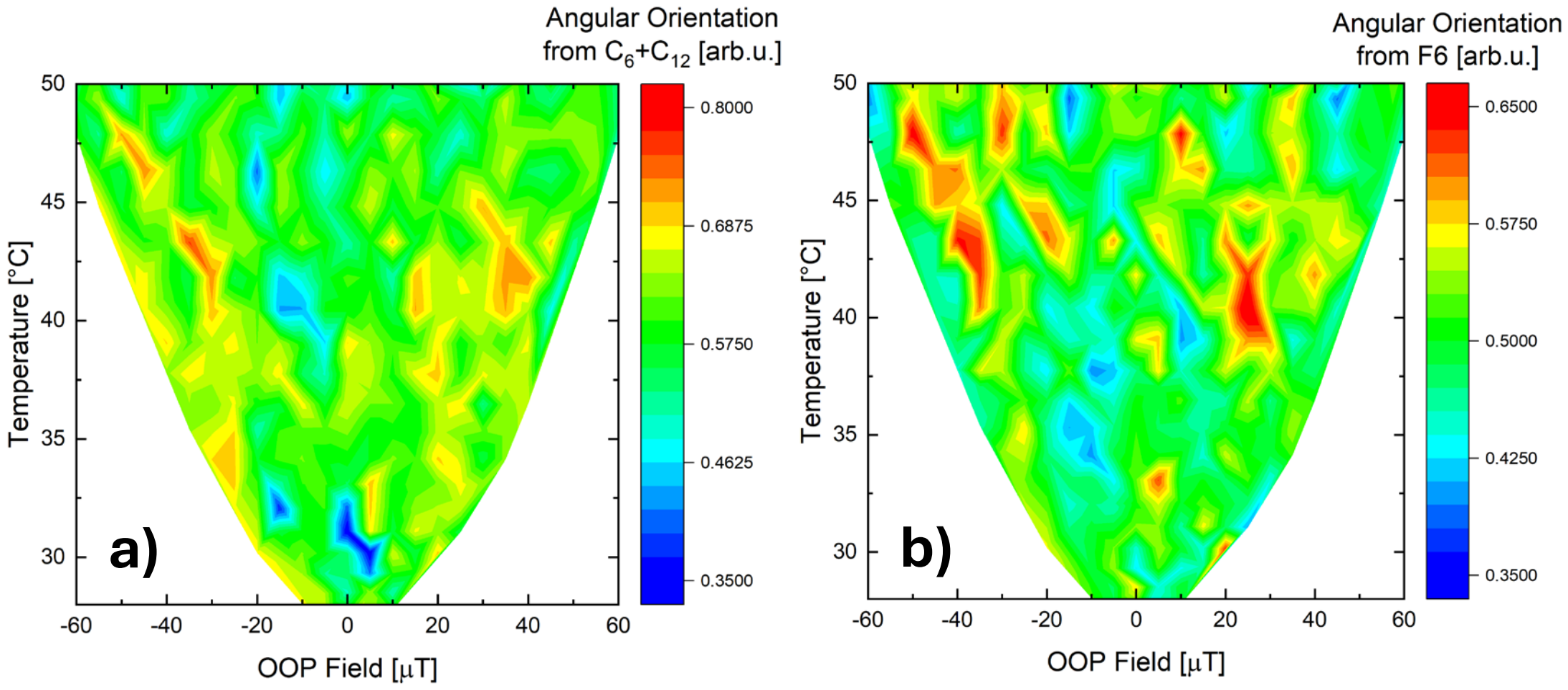

**Figure 5.** Angular order parameter as a function of out-of-plane field and temperature, estimated from the diffraction metrics through the calibration and the real-space reference. (a) the estimate from $C_6$+$C_{12}$ and (b) the estimate from $F_6$.

Both harmonic metrics follow the real-space order, so the diffraction can stand in for the imaging-and-segmentation evaluation process. Compared against the Kerr map of Fig. 2a, after a small rigid alignment within the measurement uncertainty (up to about 5 µT in field), the amplitude sum $C_6$+$C_{12}$ reproduces the field and temperature dependence of the bond-orientational order parameter, with the agreement clearest on the field and temperature averaged maps. The two metrics are complementary: $C_6$+$C_{12}$ is the more sensitive indicator for locating and ranking the more ordered states, while F6 maps onto the absolute order parameter through its calibration (Fig. 5). The correlation coefficients and the absolute agreement are reported in the Supplementary Information, and the calibration constants are specific to this analysis pipeline and would be re-determined for other systems.

Magneto-optical diffraction resolves the ordering across the range probed here and reproduces its field and temperature dependence, even though the lattice in our sample is only moderately ordered, with angular order around 0.6, in the liquid-like phase rather than a hexatic state. The sensitivity is currently limited at the low-order end: below about 0.5, as estimated from the maps, the angular modulation of the ring drops into the noise of the present, unoptimized setup. This is the least ordered regime, whereas the ordered states close to and within the hexatic phase are the ones of interest, and there the six reflections are sharper and the harmonic signatures stronger. Our measurement therefore probes the demanding, low-order end of the method's range, so the agreement with Kerr microscopy found here is a conservative indication that the method performs even better on more ordered lattices.

These results establish magneto-optical diffraction as a practical probe of the ordering of skyrmion lattices and periodic domain structures. From a single diffraction frame recorded in about 100 to 200 milliseconds, over a 1 mm spot that averages a large skyrmion ensemble, the method returns the lattice periodicity, the strength of the sixfold angular order, and, through the calibration, an estimate of the bond-orientational order parameter, without imaging optics and without detecting individual skyrmions. It separates the sixfold and twelvefold symmetries that distinguish an ordered lattice from a multigrain or non-topological state, a distinction not accessible from the periodicity alone. Because the readout is fast, contactless, and lensless, it suits in-situ monitoring of the ordering during device operation, rapid screening of skyrmion-hosting materials, and following the two-dimensional ordering and phase changes that are central to the use of skyrmion ensembles in probabilistic and reservoir computing [4-6, 30]. The lattice studied here is only moderately ordered, which makes this a demanding test, and the reference lattices indicate that the method performs even better on the well-ordered, hexatic lattices of primary interest. Straightforward instrumental improvements, such as a cooled camera or an intensity-stabilized source, would raise the sensitivity further. The performance shown here is a conservative baseline for the method rather than its limit.

## Acknowledgements

This research was funded by the Czech Science Foundation (project No. 23-06691S) and the Charles University grant SVV–2026–260836.

## Competing interests

The authors declare no competing interests.

## Data availability statement

The data that support the findings of this study are available from the corresponding author upon reasonable request.

## Author Contributions

JZ and MV proposed the study and devised the methodology. JZ conducted the experiments and evaluated the data under MV's supervision. JZ and MV both prepared the manuscript.

## Generative AI disclosure

During the preparation of this work, the authors used Claude (Anthropic) to assist with language editing, readability, coding parts of the evaluation programs, and with organizing and cross-checking the bibliography. All scientific content, including experimental data, data analysis, and conclusions, was produced by the authors. The authors reviewed and edited all AI-assisted output, confirmed the accuracy, and take full responsibility for the content of the publication.

# Magneto-optical diffraction as a reciprocal-space probe of skyrmion-lattice ordering

Jakub Zázvorka[1*], Martin Veis[1]

[1] Charles University, Faculty of Mathematics and Physics, Institute of Physics, Ke Karlovu 5, 121 16, Praha.

* corresponding author : jakub.zazvorka@matfyz.cuni.cz

## Supplementary Information

### *S1. Magneto-optical characterization*

The sample was characterized by magneto-optical hysteresis loops measured over the investigated temperature range (Fig. S1). The loops show perpendicular anisotropy with vanishing remanence at all temperatures, and a progressive tilt with increasing temperature that reflects the decreasing effective anisotropy as the spin-reorientation transition is approached.

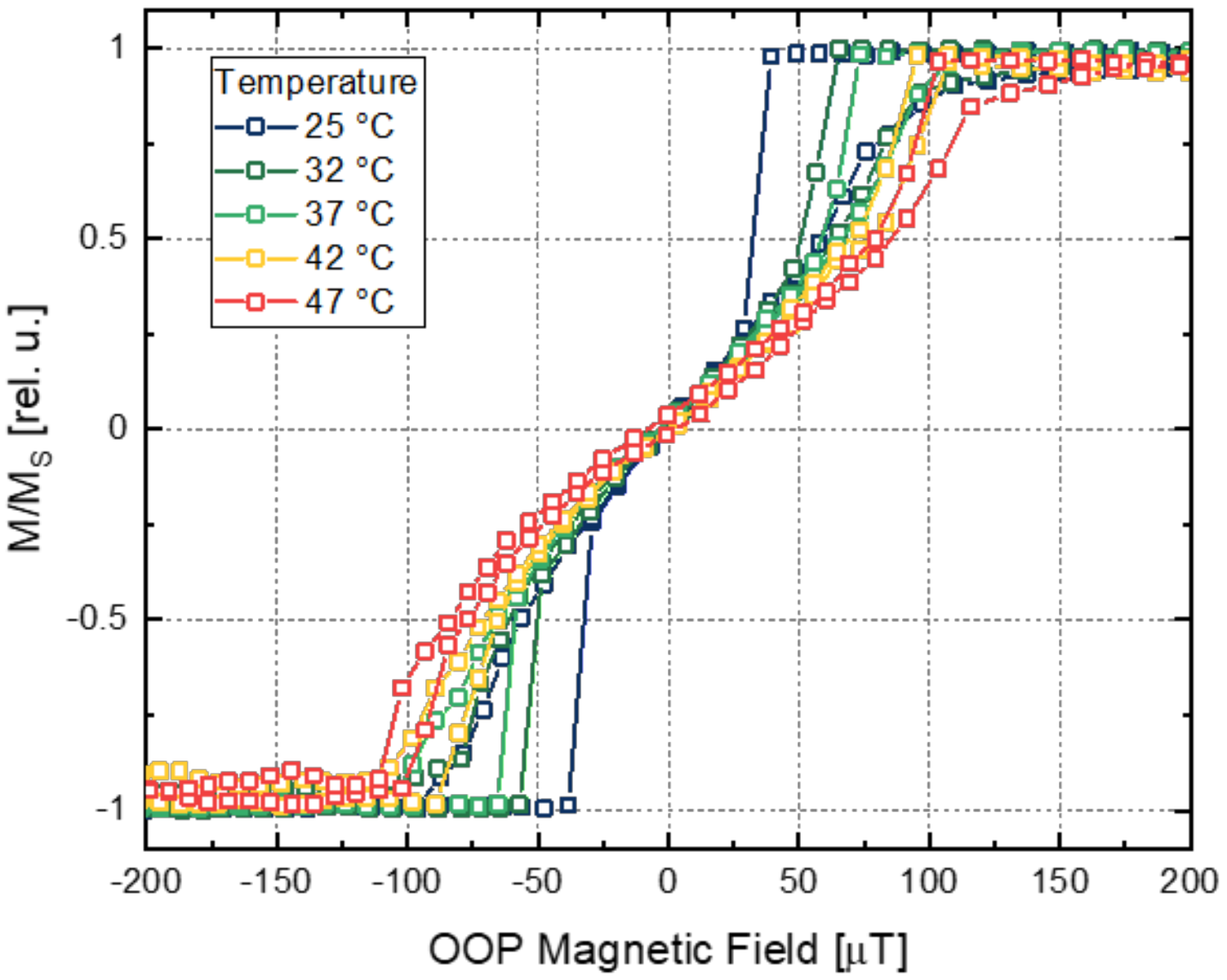

**Fig. S1:** Magnetic hysteresis loops measured by magneto-optical spectroscopy in dependence on temperature.

## *S2. Kerr microscopy evaluation*

The angular order parameter is obtained from the skyrmion positions in the Kerr images, following the procedure established previously [1]. Each image is flattened to remove the uneven illumination, the skyrmions are detected as intensity blobs and refined to sub-pixel positions, and the image is scaled from the known field of view. For each skyrmion, the local sixfold bond-orientational order parameter is computed from the directions of its nearest-neighbour bonds, obtained from the Delaunay triangulation. The value is close to one for a well-ordered hexagonal environment and drops toward zero as the neighbourhood becomes disordered. Averaging over the interior skyrmions gives the angular order parameter $\langle|\psi_6|\rangle$, which stays meaningful even when the lattice consists of several differently oriented grains. The map of $\langle|\psi_6|\rangle$ as a function of field and temperature (Fig. 2a) is the real-space reference against which the diffraction metrics are compared.

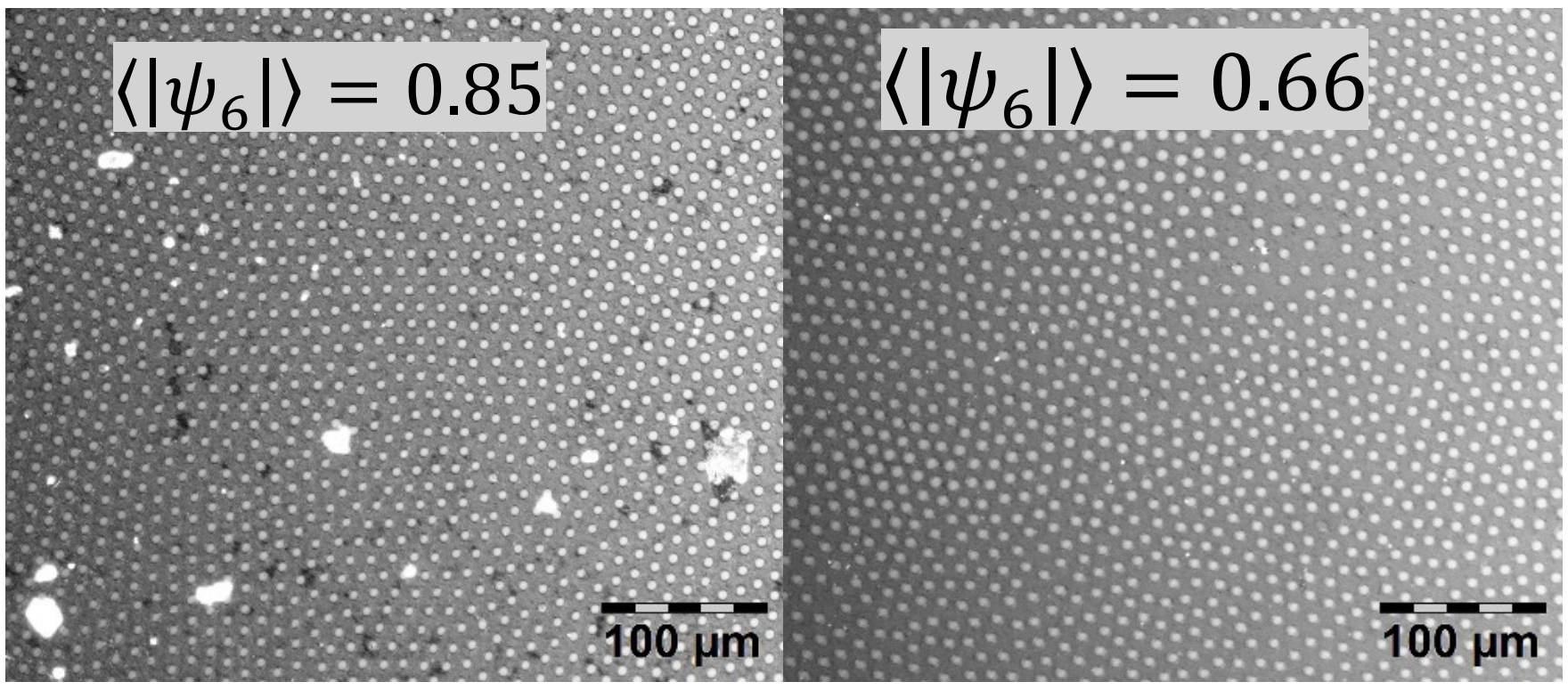

**Fig. S2.** Microscopy images of the artificial diffraction grating mimicking ordered skyrmion lattices.

## *S3. Diffraction pattern evaluation*

Each diffraction image is reduced to an azimuthal intensity profile of the ring, which is then analysed for its angular symmetry. A background frame recorded in the saturated, domain-free state is subtracted to remove stray light and the fixed-pattern noise in the camera signal. The ring centre is found automatically, first by cross-correlating the image with its 180-degree rotated copy, which locates the ring's symmetry centre, and then by refining the centre to minimize the fitted ring width. The angle-averaged radial profile is fitted with a Gaussian with a constant offset, yielding the ring radius and its width. The radius is proportional to the inverse domain periodicity, so its evolution with field and temperature already tracks changes in the average interdomain spacing, while the fitted width defines the annulus used for the angular analysis.

The intensity is accumulated along this annulus into angular bins to give the azimuthal profile $I(\theta)$. The beam stop, which blocks the intense zeroth order, casts a shadow of its holding arm across a fixed angular sector of the ring, near 170 degrees in the used geometry. These shadowed bins carry no magnetic signal and are marked as invalid. Filling the gap with zeros, or interpolating across it, would introduce a sharp step into the profile and generate spurious harmonics at all orders, including the sixfold one. The shadow sector is defined as the set of bins that remain dark in the median of all profiles in a measurement series, since the arm is static while the genuine diffraction features move with the field and temperature.

The angular content is obtained from a harmonic projection restricted to the valid bins, and not from a fast Fourier transform of the full circle. A Fourier transform assumes a complete and uniformly sampled profile, so the missing beam-stop sector would have to be filled with invented values before it could be applied. The masked projection instead uses only the measured bins, which keeps the analysis faithful to the data at the cost of a weak, quantifiable coupling between neighbouring orders through the gap. From this projection, we obtain the normalized harmonic coefficients

$$C_n = \frac{\left|\sum (I(\theta) - \langle I \rangle) \cdot e^{-in\theta}\right|}{\sum I(\theta)}$$

where the sum runs over the valid angular bins. The coefficients are dimensionless and independent of exposure and gain, so they can be compared directly between different fields, temperatures, and samples.

For a triangular skyrmion lattice, the natural symmetry is sixfold, so the informative coefficients belong to the family at multiples of six. The sixfold coefficient $C_6$ measures the coherent global sixfold modulation of the ring. It is large when a substantial part of the intensity is arranged in six similarly oriented maxima, and it is therefore the coefficient closest to the global real-space order parameter $\langle|\psi_6|\rangle$. Coefficient $C_6$ alone can underestimate the order in a lattice that is broken into several grains of different orientation, because two grains rotated by 30 degrees contribute to the sixfold term with opposite phase and partly cancel. The twelvefold coefficient $C_{12}$ recovers part of this information: the same 30 degree rotation that cancels in $C_6$ adds constructively in $C_{12}$, and $C_{12}$ also grows as the six reflections sharpen, since narrow reflections are not sinusoidal and require the higher members of the family for their description. For this reason we report $C_6$ together with $C_{12}$, and the sum $C_6 + C_{12}$ gives the closest and most robust correlation with $\langle|\psi_6|\rangle$ across the calibration set, which is the basis of the calibration equation used in the main text.

To summarize the order in a single multigrain-aware quantity, we use the sixfold power fraction $F_6$, defined as the share of the total angular power of the ring that falls in the sixfold family. Any ensemble of hexagonal grain deposits its power somewhere in this family, so $F_6$ captures the hexagonal order even when no single orientation dominates, which is the regime of our sample. Parameter $F_6$ does not start from zero for a structureless ring: the family occupies a fixed fraction of the analysed orders, giving a random baseline near 0.18, so $F_6$ has to be read against this baseline and not against zero. The two-dimensional map of $F_6$ in Fig. 2 is interpreted on this basis.

As a complementary and noise-robust measure, we compute the circular autocorrelation of the azimuthal profile, in which sixfold order appears as maxima at 60 and 120 degrees. The autocorrelation accumulates the coherent periodic content of the profile and suppresses broadband noise, so a weak periodicity can be seen in it even when the corresponding harmonic amplitude is close to the noise floor. We evaluate the autocorrelation of the measured profile, which still contains the twofold modulation arising from the inhomogeneous illumination and collection of the diffraction pattern. Keeping this twofold contribution present is deliberate, so that the hexagonal features are not artificially emphasized relative to the rest of the angular signal.

## *S4. Calibration with artificial lattices*

To relate the diffraction metrics to a known order parameter, artificial textures that mimic skyrmion lattices with a controlled degree of order were prepared and measured in the same way. The reference patterns were generated by micromagnetic simulations in MuMax3 [2, 3]. The model uses a 1024 x 1024 x 1 cell mesh with 1 nm cell size, saturation magnetization $M_{sat}$ = 700 kA/m, exchange stiffness $A_{ex}$ = 10 pJ/m, uniaxial out-of-plane anisotropy $Ku_1$ = 300 $kJ/m^3$, interfacial Dzyaloshinskii-Moriya interaction D = 5 $mJ/m^2$, and Gilbert damping $\alpha$ = 0.01. Starting from a random magnetization, the system was relaxed at each out-of-plane field, and the field was stepped toward saturation. The resulting states range from labyrinth to skyrmion arrangements, and their degree of ordering depends on the applied field, which provides reference lattices spanning a range of $\langle|\psi_6|\rangle$.

The simulated magnetization maps were used as masks for lithography, scaled up so that the artificial skyrmion size (about 2 micrometers radius) matches the observed skyrmions, which keeps the ratio of skyrmion distance to size comparable between simulation and experiment. The masks were transferred into a Pt/Co/Ta stack by lithography and negative etching (Fig. S2). The material differs from the sample studied here, which does not affect the calibration, since only a periodic texture of known order parameter is required. The artificial lattices were measured on the diffraction setup and evaluated with the identical pipeline (Fig. S3). Both diffraction metrics were calibrated against the known $\langle|\psi_6|\rangle$: the amplitude sum $C_6+C_{12}$ gives the strongest correlation, while the power fraction $F_6$ gives the better absolute agreement.

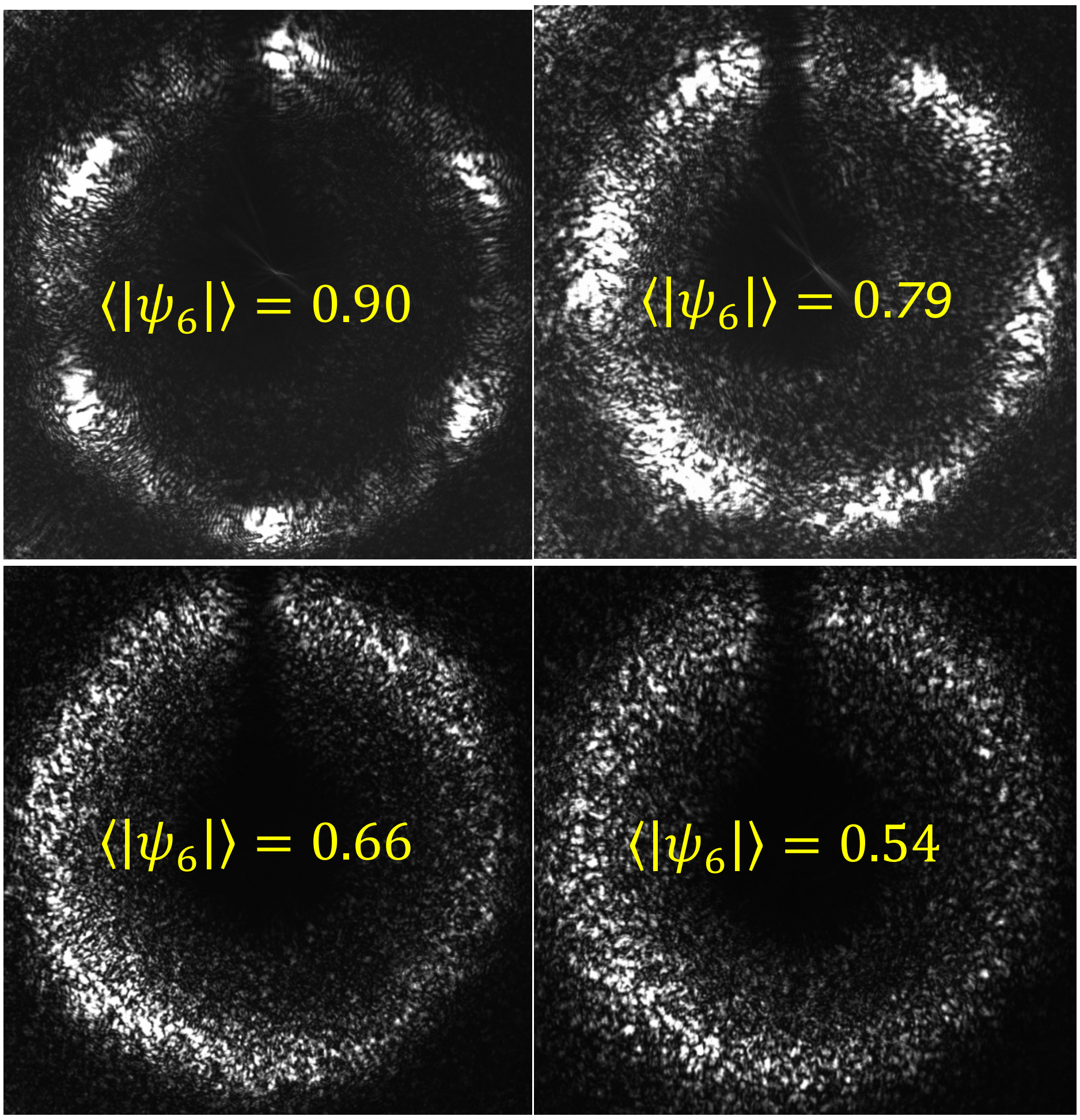

**Fig. S3:** Diffraction pattern of the artificial lattice with different angular order parameters.